\documentclass[aps,pra,twocolumn,superscriptaddress,longbibliography,nofootinbib]{revtex4-2}

\usepackage{graphicx}
\usepackage{amsmath,amssymb}
\usepackage{bm}
\usepackage{xcolor}
\usepackage[colorlinks=true,allcolors=blue!60!black]{hyperref}

\newcommand{\Tint}{T_{\mathrm{int}}}
\newcommand{\Ntot}{N_{\mathrm{tot}}}
\newcommand{\sigdd}{\sigma_{\mathrm{det+TDC}}}
\newcommand{\taue}{\hat{\tau}}

\newcommand{\Ifull}{\mathcal{I}_{\mathrm{full}}}
\newcommand{\Icomp}{\mathcal{I}_{\mathrm{comp}}}
\newcommand{\Itot}{\mathcal{I}_{\mathrm{tot}}}

\begin{document}

\title{Precise Photon Arrival-Time Measurement with Shaped Pump Pulses}

\author{Usman Khan}
\affiliation{Department of Physics, Stevens Institute of Technology, Hoboken, New Jersey 07030, USA}
\affiliation{Center for Quantum Science and Engineering, Stevens Institute of Technology, Hoboken, New Jersey 07030, USA}
\author{Santosh Kumar}
\affiliation{Department of Physics, Stevens Institute of Technology, Hoboken, New Jersey 07030, USA}
\affiliation{Center for Quantum Science and Engineering, Stevens Institute of Technology, Hoboken, New Jersey 07030, USA}
\author{Yuping Huang}
\email{yhuang5@stevens.edu}
\affiliation{Department of Physics, Stevens Institute of Technology, Hoboken, New Jersey 07030, USA}
\affiliation{Center for Quantum Science and Engineering, Stevens Institute of Technology, Hoboken, New Jersey 07030, USA}

\begin{abstract}
Timing a single photon to a few picoseconds usually requires an equally fast detector. We show that shaped pump pulses can take over part of this task. Three time-offset pumps up-convert a 1560.7-nm signal photon in a multi-period periodically poled lithium niobate waveguide, so the photon's arrival delay sets how detections are shared among three output wavelengths. Programming each pump as a first-order Hermite--Gaussian (HG$_1$) waveform gives every channel a two-lobe response with steep slopes. With about two detected photons per window, a calibrated ratio estimator recovers the delay with a root-mean-square error of 7~ps. Timestamp averaging with the same 38.1-ps silicon avalanche photodiodes gives 27~ps, and Gaussian pumps analyzed identically give 9~ps. Between 100 and 400 photons, the HG$_1$ error is 2.0--2.7 times lower than the Gaussian one. Fisher-information analysis explains the gain: a converted photon carries a median timing scale of 7~ps with HG$_1$ pumps and 18~ps with Gaussian pumps, about seven times more information. At longer integration times, calibration mismatch and ambiguity between distant delays, not counting noise, limit the error. The pump waveform thus becomes a programmable resource for few-photon timing with room-temperature detectors, relevant to single-photon lidar and quantum clock synchronization.
\end{abstract}

\maketitle

\section{Introduction}
\label{sec:intro}

Many optical measurements come down to one question: when did a photon arrive? Time-correlated single-photon counting answers it by timestamping each detection and accumulating a histogram of arrival times~\cite{becker2005advanced}. This simple idea underpins single-photon lidar and three-dimensional imaging~\cite{mccarthy2009long,kirmani2014first,rapp2021high,hadfield2023single}, fluorescence-lifetime microscopy~\cite{becker2012fluorescence,hirvonen2020fast}, and the timing and synchronization layers of quantum communication links~\cite{giovannetti2001quantum,liao2017satellite,sidhu2021advances}. In many of these settings, the returning light is weak, and only a handful of photons are available for each measurement~\cite{kirmani2014first,shin2016photon,rehain2020noise}. The amount of timing information each detected photon provides then decides how well the whole system performs~\cite{shin2016photon,hadfield2023single}.

The precision of a single timestamp is set by the timing jitter of the detector and its readout electronics~\cite{hadfield2009single,eisaman2011invited}. Silicon avalanche photodiodes (Si-APDs) work at room temperature but typically add tens of picoseconds of jitter~\cite{cova1996avalanche,ceccarelli2021recent}. InGaAs/InP avalanche diodes, used at telecom wavelengths, face similar limits and higher noise~\cite{zhang2015advances}. Superconducting nanowire single-photon detectors have reached a jitter of 4.3~ps (full width at half maximum) at 1550~nm~\cite{korzh2020demonstration}, but they need cryogenic cooling~\cite{natarajan2012superconducting,esmaeilzadeh2021superconducting}. When $N$ photons are detected, averaging their timestamps reduces the error only as $\sigma/\sqrt{N}$, where $\sigma$ is the single-shot jitter~\cite{becker2005advanced,khan2026precise}. With detectors near 40~ps of jitter, reaching a few picoseconds therefore takes a hundred photons or more. That is exactly the resource that photon-starved applications lack.

Nonlinear optics offers a way around this limit: the fine timing is done optically, before the photon reaches the detector~\cite{kolner1989temporal,raymer2012manipulating}. In up-conversion gating, a short pump pulse samples the signal through sum-frequency generation (SFG). This gives sub-picosecond resolution, but the gate delay must be scanned~\cite{kuzucu2008time}. Time lenses stretch the temporal profile of single photons so that slower detectors can resolve it~\cite{kolner1989temporal,joshi2022picosecond}, and chirped SFG can map time-bin states onto frequency~\cite{donohue2013coherent}. Mode-selective frequency conversion, realized with shaped pumps in quantum pulse gates or quantum parametric mode sorters, converts only the temporal mode that matches the pump~\cite{eckstein2011quantum,brecht2015photon,ansari2018tailoring,shahverdi2017quantum,garikapati2023programmable}. Such schemes have improved noise rejection in single-photon lidar~\cite{shahverdi2018mode,rehain2020noise}. Through temporal-mode demultiplexing, they have also estimated small time and frequency separations with precision beyond what intensity measurements allow~\cite{tsang2016quantum,donohue2018quantum,ansari2021achieving}. Most of these methods, however, rely on scanned gates, femtosecond pulses, or projective measurements tailored to a known reference. That makes it hard to time photons that arrive at random~\cite{khan2026precise}.

We recently introduced a different route, in which the arrival time of a photon is converted into a wavelength distribution instead of being measured directly~\cite{khan2026precise}. Three spectrally separated pump pulses, offset in time, up-convert a signal photon in a multi-period periodically poled lithium niobate (PPLN) waveguide. The photon's delay then decides how its detections are shared among three SFG channels. A calibrated ratio estimator recovered the delay with a root-mean-square error (RMSE) of 0.57~ps from 5~ms of data on a 0.1-ps grid. It used silicon detectors with 38~ps of jitter and outperformed timestamp averaging when only a few photons were detected. Because nothing is scanned, the scheme stays ready for photons that arrive at random times.

In that scheme, the timing information lies in how steeply each channel's count rate changes with delay. This is what the Fisher information measures~\cite{kay1993fundamentals,chao2016fisher}. The shape of the pump pulses is therefore a natural design parameter. Shaped pumps already control temporal-mode interactions in nonlinear waveguides~\cite{brecht2015photon,ansari2018tailoring,kowligy2014quantum,manurkar2016multidimensional}. They have also been used to sort optical temporal modes~\cite{shahverdi2017quantum,garikapati2023programmable}. With line-by-line shaping of an optical frequency comb, the pump waveform can be reprogrammed in software without changing any hardware~\cite{jiang2005line,cundiff2010optical,weiner2011ultrafast}.

Here we keep the signal Gaussian (HG$_0$) and replace the Gaussian pumps of Ref.~\cite{khan2026precise} with first-order Hermite--Gaussian (HG$_1$) pumps. We derive the HG$_1$ response in an intensity-overlap model. Each channel develops two lobes around a central depression, which adds steep slopes on both sides of the channel center. The measured responses show this two-lobe structure in all three channels. With two recorded photons per nonempty window, the ratio estimator recovers the delay with an RMSE of about 7~ps. Timestamp averaging with the same detectors gives 27~ps.

To isolate the role of the pump shape, we analyze the Gaussian-pump data set, recorded on the same platform, with the same protocol. We then compare the two pumps at equal numbers of recorded photons. The HG$_1$ pumps give the lower error at every photon number we test. Their advantage grows from 1.2--1.3 times at two photons to 2.0--2.7 times between 100 and 400 photons. The added slopes come at a price, though. Some distant delays produce similar channel ratios, which shows up as plateaus and occasional large errors in the reconstruction. To separate these effects, we develop a Fisher-information decomposition. It splits the timing information into a part carried by the channel fractions and a part carried by the total count rate. Under a common protocol, one converted photon carries a median timing scale of 7~ps with HG$_1$ pumps and 18~ps with Gaussian pumps. At longer integration times, the HG$_1$ error is limited by calibration mismatch and ambiguity rather than by counting noise.

\section{Principle}
\label{sec:principle}

\subsection{Time-to-frequency mapping}
\label{sec:mapping}

The measurement converts a delay into a pattern of detector clicks. A signal photon at angular frequency $\omega_s$ meets $M$ pump pulses at frequencies $\omega_{p,i}$ ($i=1,\dots,M$) inside a waveguide with $M$ quasi-phase-matched sections~\cite{fejer1992quasi,khan2026precise}. Each section is designed to phase-match SFG between the signal and one of the pumps, producing a photon at $\omega_i=\omega_s+\omega_{p,i}$~\cite{boyd2020nonlinear,kumar1990quantum}. Pump $i$ is centered at time $\delta_i$. The pumps are staggered, so a signal arriving at delay $\tau$ overlaps each of them by a different amount as shown in Fig.~\ref{fig:setup}(a). The probability that the photon is converted into channel $i$, and hence detected there, then depends on $\tau$. Frequency conversion of this kind preserves the quantum state of the converted light~\cite{kumar1990quantum,huang2013mode}. PPLN waveguides make it efficient enough for single-photon up-conversion detection~\cite{albota2004efficient,langrock2005highly,pelc2011long}.

Separating the outputs with a diffraction grating and counting each with its own detector turns the delay into a vector of counts. The detectors only need to say which channel clicked, not when, so their jitter no longer limits the fine timing. The time tagger only has to assign each click to a channel and a measurement window.

\subsection{Signal and pump waveforms}
\label{sec:waveforms}

We take the signal to be the Gaussian (HG$_0$) temporal mode centered at $\tau$,
\begin{equation}
E_s(t,\tau)=\left(\frac{U_s}{\sqrt{\pi}\,s_s}\right)^{1/2}
\exp\!\left[-\frac{(t-\tau)^2}{2s_s^2}\right],
\label{eq:signal}
\end{equation}
with temporal scale $s_s$ and pulse energy $U_s=\int|E_s|^2\,dt$. Each pump is the first-order Hermite--Gaussian (HG$_1$) mode~\cite{brecht2015photon,raymer2020temporal},
\begin{equation}
E_{p,i}(t)=\left(\frac{2U_{p,i}}{\sqrt{\pi}\,s_i}\right)^{1/2}
\frac{t-\delta_i}{s_i}\,
\exp\!\left[-\frac{(t-\delta_i)^2}{2s_i^2}\right],
\label{eq:pump}
\end{equation}
centered at $\delta_i$ with scale $s_i$ and energy $U_{p,i}$. The field has two lobes of opposite sign, so its phase jumps by $\pi$ at $t=\delta_i$.

Hermite--Gaussian modes keep their form under the Fourier transform~\cite{raymer2020temporal}. With $\Omega=\omega-\omega_{p,i}$, the spectral amplitude of Eq.~\eqref{eq:pump} is proportional to $\Omega s_i\exp(-\Omega^2s_i^2/2)\,e^{i\Omega\delta_i}$. An HG$_1$ pump therefore needs two spectral lobes whose phases differ by $\pi$. A line-by-line pulse shaper can write this pattern directly onto the lines of a frequency comb~\cite{jiang2005line,huang2008spectral,weiner2011ultrafast}. A spectrum analyzer records only the spectral power, $|\Omega|^2 s_i^2 e^{-\Omega^2 s_i^2}$, and is blind to the $\pi$ step. Confirming the realized field therefore requires a phase-sensitive measurement~\cite{monmayrant2010guide,weiner2011ultrafast}. In this work, we characterize the timing gate through its measured delay response.

\subsection{\texorpdfstring{HG$_1$}{HG1} response in the intensity-overlap model}
\label{sec:response}

Assume that the phase-matching acceptance and the output filters are broad compared with the pulse bandwidths. The SFG field then follows the product $E_{p,i}(t)E_s(t,\tau)$, and the number of converted photons is proportional to the intensity overlap~\cite{boyd2020nonlinear,kuzucu2008time,khan2026precise}
\begin{equation}
\mathcal{O}_i(\tau)=\int |E_{p,i}(t)|^2\,|E_s(t,\tau)|^2\,dt .
\label{eq:overlap_def}
\end{equation}
Inserting Eqs.~\eqref{eq:signal} and~\eqref{eq:pump} and evaluating the Gaussian integral gives
\begin{equation}
\mathcal{O}_i(\tau)=\frac{U_{p,i}U_s}{\sqrt{\pi}\,w_i}
\left[\frac{s_s^2}{w_i^2}+\frac{2s_i^2\Delta_i^2}{w_i^4}\right]
\exp\!\left(-\frac{\Delta_i^2}{w_i^2}\right),
\label{eq:hg_overlap}
\end{equation}
with $\Delta_i=\tau-\delta_i$ and $w_i^2=s_i^2+s_s^2$. For a Gaussian pump the same calculation gives a single Gaussian in $\Delta_i$~\cite{khan2026precise}. For an HG$_1$ pump the Gaussian is multiplied by a quadratic in delay, which can open a depression at the center of the response.

\begin{figure*}[t]
\centering
\includegraphics[width=0.95\textwidth]{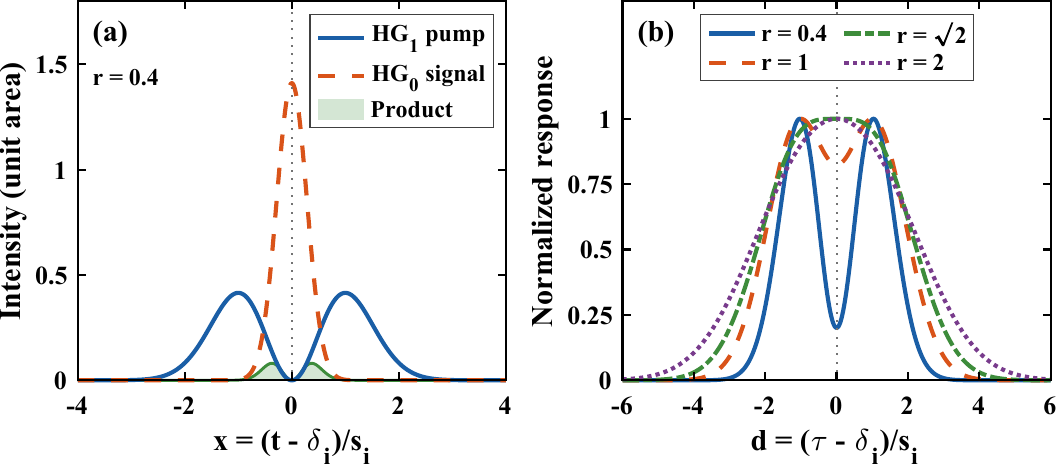}
\caption{Ideal HG$_1$ response in the intensity-overlap model, with $x=(t-\delta_i)/s_i$ and $d=(\tau-\delta_i)/s_i$. (a)~Unit-area pump and signal intensities at exact alignment, for the experimental ratio $r=s_s/s_i=0.4$. Their product (shaded) has a nonzero area. (b)~Delay response of Eq.~\eqref{eq:hg_overlap} for $r=0.4$, 1, $\sqrt{2}$, and 2, each normalized to its maximum; the two maxima merge at $r=\sqrt{2}$. Dotted lines mark the pump center.}
\label{fig:theory}
\end{figure*}

The shape of the response is controlled by the ratio $r=s_s/s_i$, as shown in the Fig.~\ref{fig:theory}(b). For $s_s^2<2s_i^2$ the center is a local minimum, and the two maxima sit at
\begin{equation}
\Delta_{i,\pm}=\pm\,w_i\sqrt{1-\frac{s_s^2}{2s_i^2}} .
\label{eq:maxima}
\end{equation}
Increasing $r$ fills the depression; the maxima merge at $r=\sqrt{2}$, and a single peak remains for larger ratios. At exact alignment the response does not vanish:
\begin{equation}
\mathcal{O}_i(\delta_i)=\frac{U_{p,i}U_s\,s_s^2}{\sqrt{\pi}\,w_i^3}.
\label{eq:center}
\end{equation}
This is worth stressing, because a centered HG$_0$ signal and HG$_1$ pump are orthogonal as fields. The SFG detected here measures an intensity overlap, not a field overlap, so a signal of finite width still overlaps both lobes as shown in Fig.~\ref{fig:theory}(a). A field-overlap measurement of the kind used in quantum pulse gates would instead give zero at the center~\cite{eckstein2011quantum,donohue2018quantum}.

The two lobes add steep flanks on either side of each channel center. Steeper flanks mean that the count rate changes faster with delay, which is what improves timing from a few photons (Sec.~\ref{sec:fisher}). They also mean that a single channel takes the same value at two delays, one on each side of its center. The staggered channels break this symmetry, but only where their responses overlap sufficiently.

\subsection{Count model and delay estimator}
\label{sec:estimator}

In an integration window of duration $\Tint$, channel $i$ records $N_i$ counts with mean $\Tint\lambda_i(\tau)$, where
\begin{equation}
\lambda_i(\tau)=\kappa_i\,\mathcal{O}_i(\tau)+b_i
\label{eq:rate}
\end{equation}
is the registered rate~\cite{khan2026precise}. The factor $\kappa_i$ collects the pulse repetition rate and the conversion, filtering, collection, and detection efficiencies, and $b_i$ is the background rate. Because the pumps repeat at the 25-GHz comb rate, the response repeats every 40~ps.

We estimate the delay from how the counts are shared among the channels~\cite{khan2026precise}. A measurement window gives the ratio vector $\mathbf{r}=(r_1,\dots,r_M)$ with
\begin{equation}
r_i=\frac{N_i}{\Ntot},\qquad \Ntot=\sum_{j=1}^{M}N_j ,
\label{eq:ratio}
\end{equation}
defined whenever $\Ntot\ge1$. A separate calibration at known delays $\tau_g$ on a grid $\mathcal{G}$ gives the reference vectors $\mathbf{R}(\tau_g)$, computed in the same way from the calibration counts. The estimate is the grid point whose reference is closest to the measurement,
\begin{equation}
\taue=\arg\min_{\tau_g\in\mathcal{G}} D(\tau_g),\qquad
D(\tau_g)=\big\|\mathbf{r}-\mathbf{R}(\tau_g)\big\|_2^2 .
\label{eq:estimator}
\end{equation}
Ratios cancel slow drifts that scale all channels together, such as changes in signal power or coupling. They also carry information that a single count trace does not. Every ratio depends on all channels through $\Ntot$, so its maximum can occur at a different delay from the maximum of the corresponding count trace.

We quantify timing performance by the RMSE over $N_{\mathrm{eval}}$ windows with valid estimates,
\begin{equation}
\mathrm{RMSE}=\left[\frac{1}{N_{\mathrm{eval}}}\sum_{k=1}^{N_{\mathrm{eval}}}\left(\taue_k-\tau_k\right)^2\right]^{1/2},
\label{eq:rmse}
\end{equation}
where $\tau_k$ is the applied delay. In the figures, the applied and estimated delays are labeled $\tau_{\mathrm{true}}$ and $\tau_{\mathrm{est}}$. As a direct-detection (DD) reference, we use the error of averaging $N$ independent timestamps, each with the combined detector and time-to-digital converter (TDC) jitter $\sigdd$~\cite{khan2026precise},
\begin{equation}
\mathrm{RMSE}_{\mathrm{DD}}(\Tint)=\frac{\sigdd}{\sqrt{\overline{N}(\Tint)}} ,
\label{eq:dd}
\end{equation}
where $\overline{N}$ is the mean number of recorded photons per nonempty window.

\section{Experiment}
\label{sec:setup}

\begin{figure*}[t]
\centering
\includegraphics[width=0.92\textwidth]{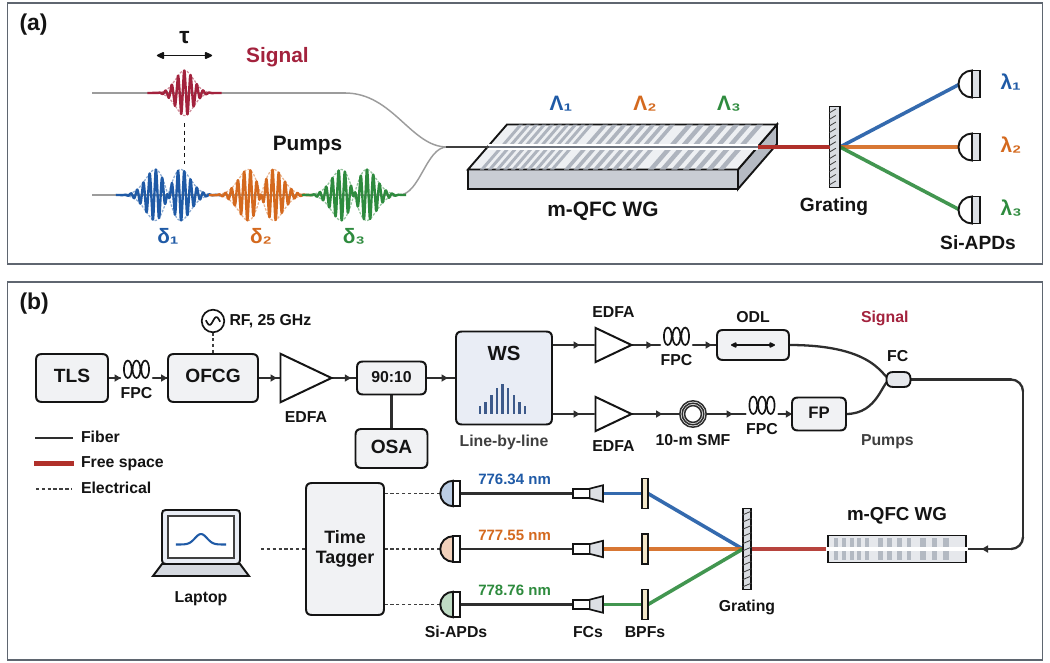}
\caption{Concept and setup. (a)~Three HG$_1$ pumps (1544.8, 1549.6, and 1554.4~nm), offset in time by $\delta_1$--$\delta_3$, up-convert a Gaussian signal photon (1560.7~nm) that arrives at delay $\tau$. Each poling section ($\Lambda_1$--$\Lambda_3$) phase-matches one pump, and a grating sends the outputs ($\lambda_1$--$\lambda_3$) to separate Si-APDs. The delay therefore sets how the detections are shared among the channels. (b)~Experimental setup. TLS, tunable laser source; FPC, fiber polarization controller; OFCG, optical frequency comb generator; EDFA, erbium-doped fiber amplifier; OSA, optical spectrum analyzer; WS, waveshaper; ODL, optical delay line; SMF, single-mode fiber; FP, fiber polarizer; FC, fiber coupler; m-QFC WG, multichannel quantum frequency converter waveguide; BPF, band-pass filter; Si-APD, silicon avalanche photodiode.}
\label{fig:setup}
\end{figure*}

The experiment uses the platform of Ref.~\cite{khan2026precise}, shown in Fig.~\ref{fig:setup}; only the pump waveforms are changed. A tunable continuous-wave laser seeds a fiber-based optical frequency comb generator driven at 25~GHz. This sets both the comb-line spacing and the 40-ps repetition period of every pulse train. After amplification in an erbium-doped fiber amplifier, a programmable line-by-line shaper (Finisar WaveShaper 16000A) sets the amplitude and phase of each comb line~\cite{jiang2005line,cundiff2010optical}. In this way, it synthesizes the signal and the three pumps. The signal at 1560.666~nm is a Gaussian pulse with an intensity full width at half maximum (FWHM) of about 2~ps ($s_s\approx1.2$~ps). The pumps are centered at 1544.775, 1549.575, and 1554.385~nm.

For this work, the spectral amplitude and phase written to each pump are changed from a Gaussian to the HG$_1$ design of Eq.~\eqref{eq:pump}: two spectral lobes with a $\pi$ phase difference. Each pump has $s_i\approx3.0$~ps, which corresponds to a 5-ps intensity FWHM of its Gaussian envelope. The width ratio is therefore $r=s_s/s_i\approx0.4$. A 10-m single-mode fiber in the pump arm adds chromatic dispersion. Together with the programmed spectral phase, it offsets the three pumps in time. An optical delay line in the signal arm sets the applied delay $\tau$. In the pump arm, the dispersive fiber is followed by a fiber polarization controller and a fiber polarizer. A fiber coupler then combines the pumps with the signal before the waveguide.

The combined light is coupled into a multi-period PPLN waveguide with three poling sections, each with its own period, held at $39.4\pm0.1\,^{\circ}$C~\cite{khan2026precise}. We refer to it as the multichannel quantum frequency converter (m-QFC) waveguide. Each section phase-matches SFG between the signal and one pump, producing outputs at 776.34, 777.55, and 778.76~nm. A diffraction grating separates the three outputs in free space. Each output passes through cascaded 1-nm band-pass filters and is coupled into fiber for detection by a Si-APD. A time tagger (Swabian Instruments) records the detections and passes them to a computer. The combined detector and TDC jitter is $\sigdd=38.1$~ps, measured from a trigger-referenced histogram~\cite{khan2026precise}.

The HG$_1$ pumps use different spectral settings from the Gaussian pumps of Ref.~\cite{khan2026precise}, so their delay responses are calibrated separately. The calibration includes the effects of conversion, filtering, collection, and detection in each channel. The Gaussian-pump data used for comparison in Secs.~\ref{sec:benchmark} and~\ref{sec:fisher_compare} were recorded on the same platform. They form a separate data set from the one analyzed in Ref.~\cite{khan2026precise}. We report delays relative to an arbitrary zero, chosen so that the plotted range lies within one 40-ps comb period.

\section{Results}
\label{sec:results}

\subsection{Two-lobe channel responses}
\label{sec:counts}

\begin{figure*}[t]
\centering
\includegraphics[width=0.95\textwidth]{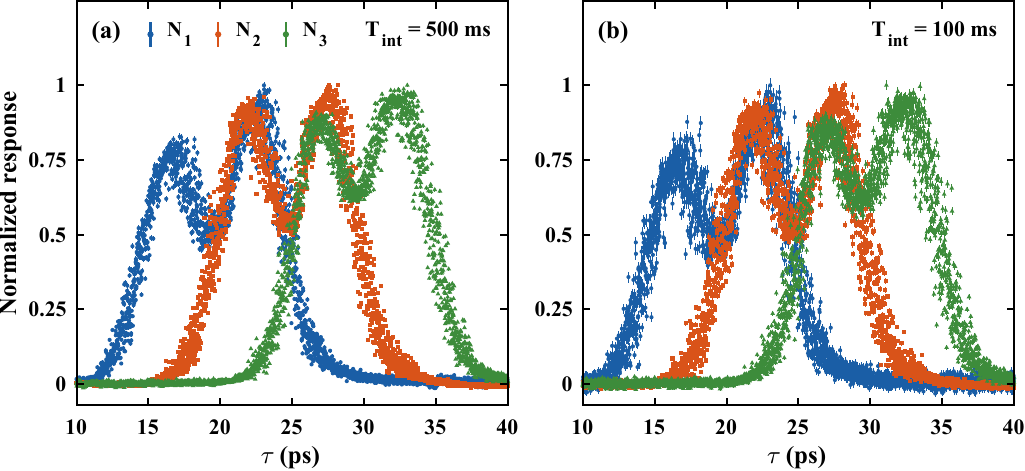}
\caption{Measured channel responses with HG$_1$ pumps at $\Tint=500$~ms (a) and 100~ms (b). Points show $N_1$ (blue), $N_2$ (orange), and $N_3$ (green), each with its off-pulse level (median over 0--8~ps) subtracted and normalized to its maximum. Error bars are $\sqrt{N_i}$, scaled by the same factor.}
\label{fig:counts}
\end{figure*}

All three channels show the two-lobe response predicted by Eq.~\eqref{eq:hg_overlap}, at both integration times as shown in Fig.~\ref{fig:counts}. The lobes are about 6~ps apart, close to the 6.2~ps that Eq.~\eqref{eq:maxima} gives for $r\approx0.4$. Each trace is background subtracted and normalized to its maximum. Their response regions overlap, so the share of the total count carried by each channel changes continuously with delay. This changing share is what the estimator reads. Neighboring channels overlap strongly. The second lobe of $N_1$ falls under the first lobe of $N_2$, and likewise for $N_2$ and $N_3$.

Before normalization, the peak counts differ from channel to channel. Differences in pump energy and in conversion and detection efficiency explain this, and the calibration absorbs all of them. The error bars show the Poisson uncertainty $\sqrt{N_i}$, scaled by the same factor. They are relatively larger at the shorter integration time.

The central minima stay above zero in both panels. Equation~\eqref{eq:center} predicts a nonzero center for a signal of finite width, at about 20\% of the maximum for $r\approx0.4$. The measured minima lie at about 50--65\%, so imperfections in the shaped waveforms, such as an incomplete $\pi$ step or residual spectral phase, likely fill the depression further. A constant background is removed by the off-pulse subtraction. The conversion traces alone cannot separate these contributions.

\subsection{Ratio-based delay reconstruction}
\label{sec:ratios}

\begin{figure*}[t]
\centering
\includegraphics[width=0.95\textwidth]{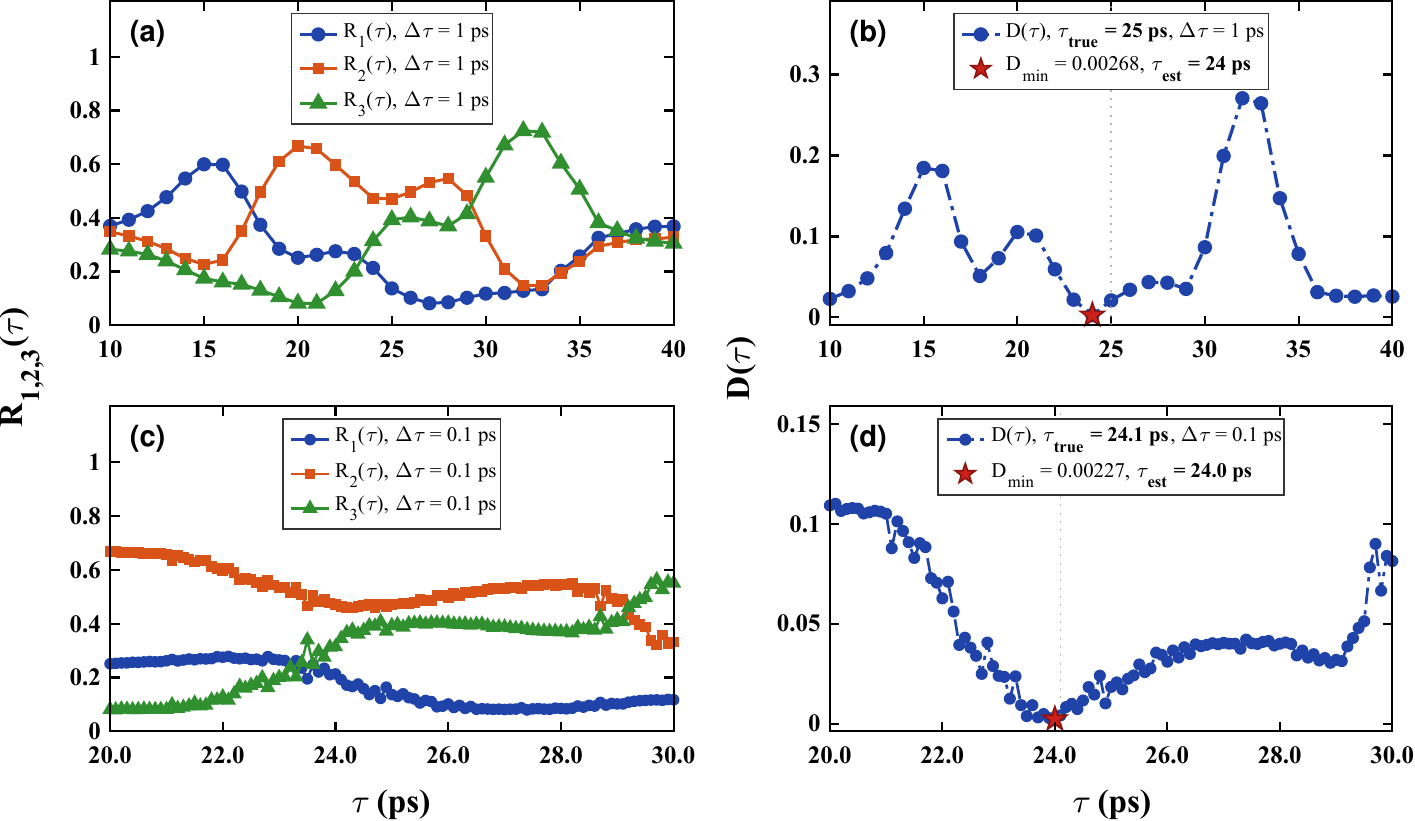}
\caption{Ratio calibration and example reconstructions on the 1-ps (a),(b) and 0.1-ps (c),(d) grids. (a),(c)~Reference ratios. (b),(d)~Distance $D$ of Eq.~\eqref{eq:estimator} for one 100-ms window. Dotted lines mark the applied delays, and stars mark the minima of $D$ over the full grid.}
\label{fig:ratios}
\end{figure*}

We apply the estimator of Eq.~\eqref{eq:estimator} with all three channels, using every window with at least one detected photon. The reference vectors come from calibration counts at known delays. The estimator is always tested on counts that were not used for calibration. For Figs.~\ref{fig:ratios}, \ref{fig:retrieval}, and~\ref{fig:fisher}, the calibration is a separate scan over the same delays.
The benchmark of Sec.~\ref{sec:benchmark} uses a held-out split within each recording.

Two examples show how a measured ratio vector becomes a delay estimate as shown in Fig.~\ref{fig:ratios}. On the 1-ps grid shown in Figs.~\ref{fig:ratios}(a) and~\ref{fig:ratios}(b), an applied delay of $\tau=25.0$~ps gives $\taue=24.0$~ps with $D_{\min}\approx0.00268$. On the 0.1-ps grid shown in Figs.~\ref{fig:ratios}(c) and~\ref{fig:ratios}(d), $\tau=24.1$~ps gives $\taue=24.0$~ps with $D_{\min}\approx0.00227$. The absolute errors in these two examples are 1.0 and 0.1~ps.

A small $D_{\min}$ means that the measurement matches some reference well. It does not, on its own, guarantee that the match is unique. The two-lobe responses can produce similar ratio vectors at widely separated delays, which creates several minima in $D$. Even where the ratios change quickly with delay, a distant region of the grid may offer an almost equally good match, and noise then decides which minimum wins. A finer grid adds candidates but not distinguishability, as we also found for Gaussian pumps~\cite{khan2026precise}. For this reason, the estimator always searches the complete calibration set $\mathcal{G}$, not only the interval shown in the figures. We also judge timing performance from repeated measurements rather than from single examples.

\subsection{Reconstruction across the tested delays}
\label{sec:retrieval}

\begin{figure*}[t]
\centering
\includegraphics[width=0.95\textwidth]{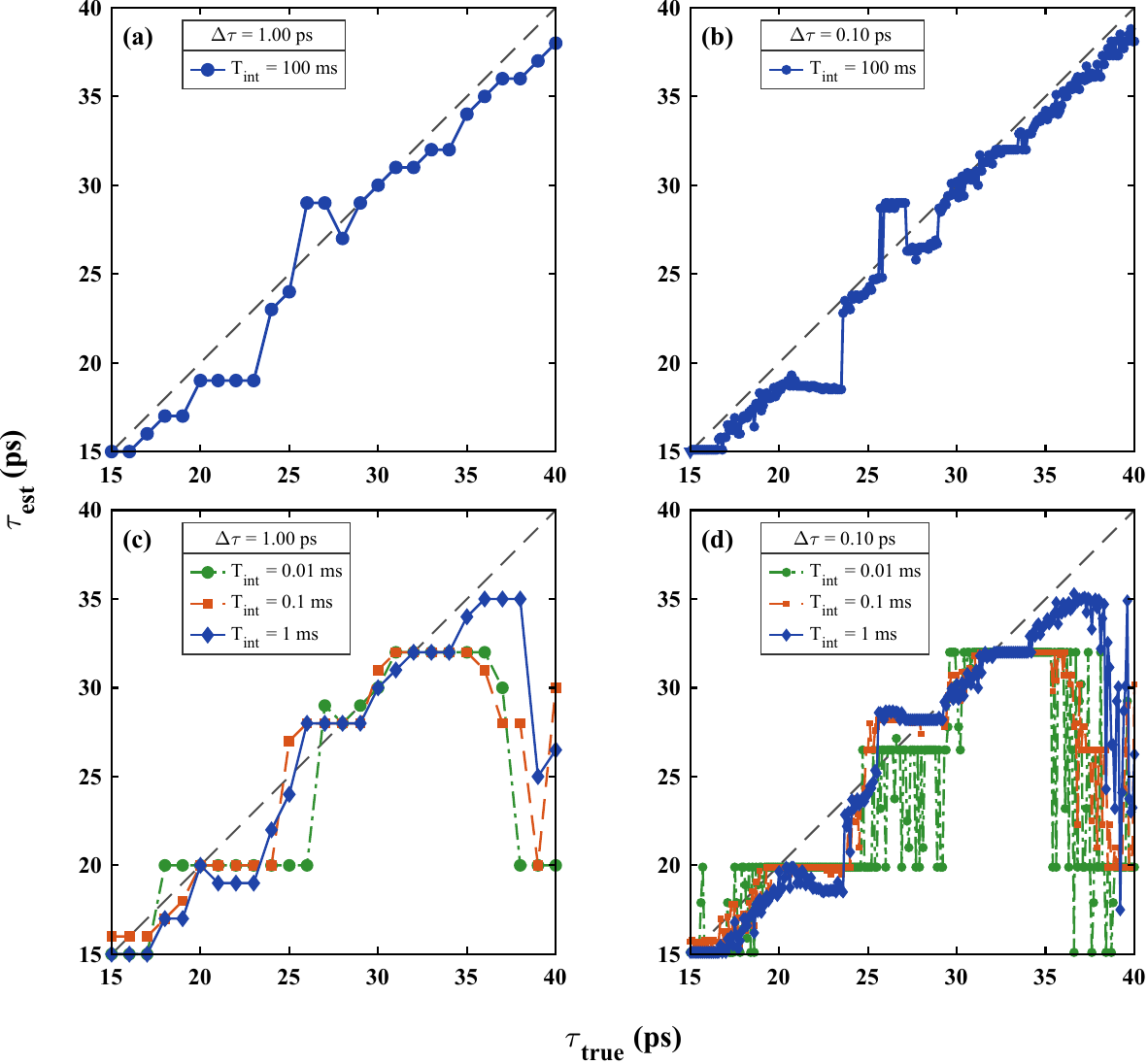}
\caption{Estimated versus applied delay on the 1-ps (a),(c) and 0.1-ps (b),(d) grids, for $\Tint=100$~ms (a),(b) and 0.01, 0.1, and 1~ms (c),(d). Markers are medians over the nonempty windows at each delay. Dashed lines mark ideal agreement, and triangles mark medians below the plotted range.}
\label{fig:retrieval}
\end{figure*}

We next compare the reconstructed and applied delays over the displayed interval of 15--40~ps as shown in Fig.~\ref{fig:retrieval}. Panels ~\ref{fig:retrieval}(a) and ~\ref{fig:retrieval}(b) use $\Tint=100$~ms; panels ~\ref{fig:retrieval}(c) and ~\ref{fig:retrieval}(d) compare $\Tint=0.01$, 0.1, and 1~ms. For each applied delay, the windows are cut from the same measurement record with a common start time, so the shorter windows are contained in the longer ones. Each marker is the median of the estimates from all nonempty windows at that delay. The dashed diagonal marks perfect agreement, and the vertical distance of a point from it is the reconstruction error.

At 100~ms the estimates follow the applied delay across much of the interval. The agreement varies with delay, however. Some regions show plateaus, where several applied delays return the same estimate, and others show abrupt jumps. A few estimates fall below the displayed interval and are marked by triangles on the lower edge. At shorter integration times the overall trend is still visible, with more scatter and occasional large excursions.

Longer integration reduces relative counting noise, but it cannot remove an ambiguity that is built into the calibration. Where distant delays have similar reference vectors, the selected candidate becomes sensitive to counting noise, to calibration uncertainty, and to drift between the calibration and measurement runs. The retrieval maps show where the large errors occur. Identifying their cause in each region will require further measurements.

The RMSE of Eq.~\eqref{eq:rmse} is evaluated directly on the delay axis, without wrapping modulo the comb period. It includes estimates that fall outside the displayed interval. Windows with $\Ntot=0$ have undefined ratios and are excluded. The RMSE therefore describes the windows that yield an estimate. At low counts, it must be read together with the valid-window fraction, the share of windows that yield one.

\subsection{Low-count benchmark against Gaussian pumps}
\label{sec:benchmark}

\begin{figure*}[t]
\centering
\includegraphics[width=0.95\textwidth]{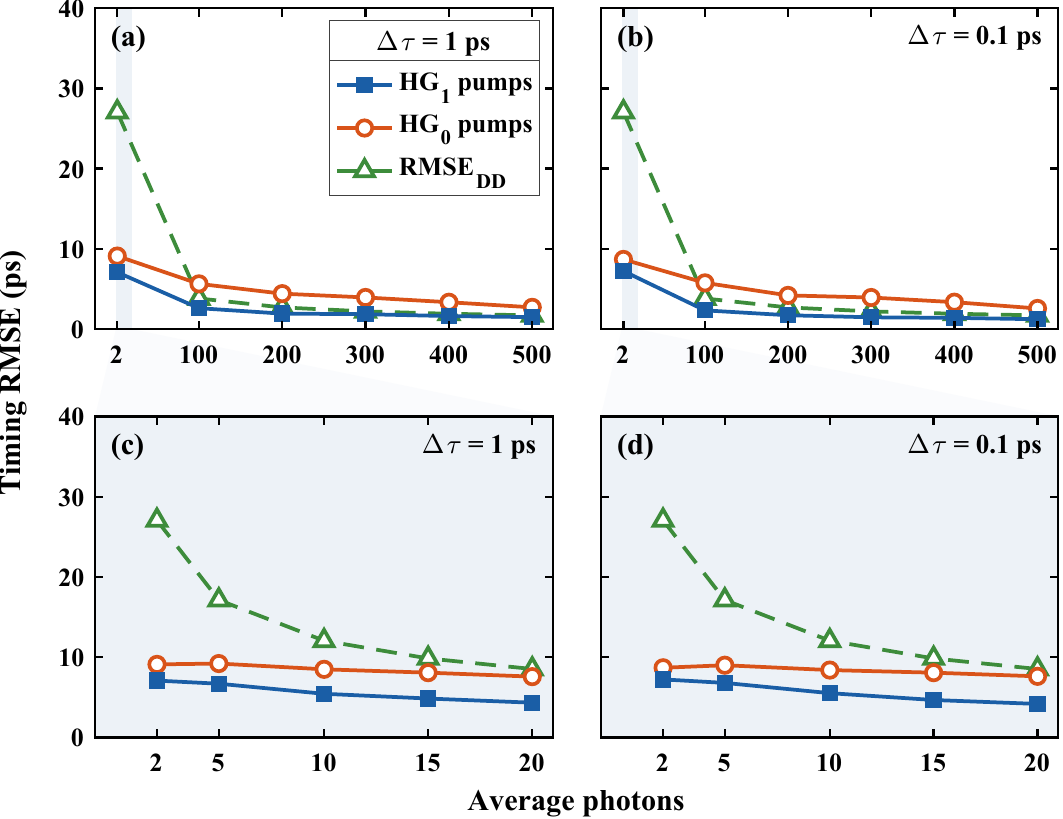}
\caption{Timing RMSE versus the mean number of recorded photons per nonempty window, for HG$_1$ pumps (squares) and Gaussian HG$_0$ pumps (circles), on the 1-ps (a),(c) and 0.1-ps (b),(d) grids. Panels (c),(d) enlarge the shaded region up to 20 photons. Both pumps use the same hold-out protocol and estimator over 21 applied delays. Triangles show the direct-detection reference $\sigdd/\sqrt{\overline{N}}$.} 
\label{fig:benchmark}
\end{figure*}

We benchmark the HG$_1$ pumps against Gaussian (HG$_0$) pumps on the same platform as shown in Fig.~\ref{fig:benchmark}. The Gaussian data form a separate set from the one in Ref.~\cite{khan2026precise}. In this set, each delay was held for 100~ms, on a 0.1-ps grid from 18 to 60~ps. We analyze both data sets in the same way. For each pump, we test 21 applied delays at 1-ps spacing near the middle of its response region. These are 15--35~ps for HG$_1$ and 30--50~ps for HG$_0$, each on its own delay axis. At every delay, one part of the recording serves as the calibration. A later part, with no overlap, supplies the test windows. For HG$_1$, the calibration is a 500-ms segment, and the test windows come from the following second. The Gaussian recordings are shorter, so their first 50~ms calibrate and their last 50~ms test. Both estimators use recorded counts and search about one comb period of calibration, on the 1-ps and 0.1-ps grids. Both are scored over nonempty windows.

We compare the pumps at equal photon numbers, not at equal integration times, because the two pump settings give different count rates. The targets are 2, 5, 10, 15, 20, 100, 200, 300, 400, and 500 photons. For each target, we set the window length so that the mean number of recorded photons per nonempty window matches it. Both pumps therefore start and end at the same photon numbers, and nothing is interpolated. The direct-detection reference of Eq.~\eqref{eq:dd} is evaluated at the same numbers, with $\sigdd=38.1$~ps.

The HG$_1$ pumps give the lower error at every photon number. Their advantage is smallest when photons are scarcest. Two photons per window take 22~$\mu$s with HG$_1$ pumps. There, the HG$_1$ RMSE is 7.1~ps on the 1-ps grid and 7.2~ps on the 0.1-ps grid shown in Figs.~\ref{fig:benchmark}(c) and~\ref{fig:benchmark}(d). The Gaussian pumps give 9.2 and 8.8~ps, and timestamp averaging gives 27~ps. Both pumps beat the reference by a wide margin, because one converted photon already narrows the delay to a fraction of the detector jitter (Sec.~\ref{sec:fisher_compare}). With so few photons, however, the ratio vector can take only a handful of values. The estimate is then coarse for either pump. As photons accumulate, the HG$_1$ error falls faster. At 20 photons, it is 4.3 and 4.2~ps, against 7.5~ps for the Gaussian pumps and 8.5~ps for the reference.

The two pumps part ways at higher photon numbers as shown in Figs.~\ref{fig:benchmark}(a) and~\ref{fig:benchmark}(b). The Gaussian error crosses the reference between 20 and 100 photons. At 100 photons, it is 5.8~ps, against 3.8~ps for the reference. The HG$_1$ error is 2.6 and 2.3~ps there. It stays below the reference up to at least 400 photons, where it is 1.6 and 1.4~ps against 1.9~ps. Between 100 and 400 photons, the HG$_1$ error is 2.0 to 2.7 times lower than the Gaussian one. Both pumps receive the same number of photons. What differs is how much each photon tells about the delay, which Sec.~\ref{sec:fisher} quantifies.

At still longer windows, the gap to the reference closes for HG$_1$ as well. At 10~ms, with about 650 photons, the reference is 1.5~ps. The HG$_1$ RMSE is 1.45~ps on the 1-ps grid and 1.09~ps on the 0.1-ps grid. On the finer grid, the bias of the per-delay mean contributes 0.58~ps, and the window-to-window spread contributes 0.92~ps, in quadrature. Both exceed the counting-noise scale at 10~ms, which is a few tenths of a picosecond (Sec.~\ref{sec:fisher_data}). The remaining error therefore comes mostly from calibration mismatch, drift, and occasional assignments to distant delays.

The Gaussian case reported 12--13~ps near two photons~\cite{khan2026precise}. That value comes from a different data set, with background-subtracted counts and a different protocol, so it is not directly comparable with the 9~ps found here.

Three points affect how these numbers should be read. First, the timestamp-averaging error also depends on how the photon number fluctuates between windows. Equation~\eqref{eq:dd} uses only the mean, as a simplified reference. Second, equal photon numbers isolate the information carried by each detected photon. In these settings, the Gaussian pumps register photons about four times faster. They reach a given photon number in about a quarter of the time. We also compared the pumps at equal window length, by interpolating between the measured points. The HG$_1$ pumps still give the lower error wherever the window lengths overlap, about 0.02--1.7~ms, but by a smaller margin. Third, a comparison at equal numbers of incident photons would also include the conversion, collection, and detection efficiencies. This matters when a gain in information per photon is turned into the integration time needed for an estimate.

\section{Fisher-information analysis}
\label{sec:fisher}

The results above raise two questions that the RMSE alone cannot answer. How much of the timing error comes from a lack of sensitivity, and how much from ambiguity? And why does a detected photon say more about the delay with HG$_1$ pumps than with Gaussian ones? Fisher information measures how strongly the distribution of counts changes with delay~\cite{kay1993fundamentals,chao2016fisher}. It describes local sensitivity only. It therefore complements the RMSE, which also includes bias, calibration mismatch, and assignments to distant candidates. We model the channels as independent Poisson processes,
\begin{equation}
N_i\sim\mathrm{Poisson}\big(\mu_i(\tau)\big),\qquad \mu_i(\tau)=\Tint\,\lambda_i(\tau),
\label{eq:poisson}
\end{equation}
with $\lambda_i$ from Eq.~\eqref{eq:rate}, rates in counts per second, $\Tint$ in seconds, and delays in picoseconds, so that the Fisher information has units of ps$^{-2}$. Primes denote derivatives with respect to $\tau$.

\subsection{Single-channel and joint information}

For one channel the Fisher information is~\cite{chao2016fisher}
\begin{equation}
\mathcal{I}_i(\tau)=\mathbb{E}\!\left[\left(\frac{\partial\ln P(N_i\mid\tau)}{\partial\tau}\right)^{\!2}\right]
=\frac{\mu_i'(\tau)^2}{\mu_i(\tau)}=\Tint\,\frac{\lambda_i'(\tau)^2}{\lambda_i(\tau)} ,
\label{eq:fi_single}
\end{equation}
where $P(N_i\mid\tau)$ is the Poisson probability of Eq.~\eqref{eq:poisson}, $\mathbb{E}$ denotes the average over $N_i$, and the second equality holds for Poisson counts. A channel is informative where its rate changes steeply compared with its counting fluctuations. With Eq.~\eqref{eq:rate} and a constant background,
\begin{equation}
\mathcal{I}_i(\tau)=\Tint\,\frac{\kappa_i^2\,\mathcal{O}_i'(\tau)^2}{\kappa_i\mathcal{O}_i(\tau)+b_i} .
\label{eq:fi_overlap}
\end{equation}
Background adds to the Poisson variance but carries no delay dependence, so it always reduces the information for a given response. The derivative $\mathcal{O}_i'$ follows directly from Eq.~\eqref{eq:hg_overlap}.

Equation~\eqref{eq:fi_overlap} makes the role of the HG$_1$ lobes explicit. The lobes create steep slopes on either side of the channel center, where $\mathcal{I}_i$ is large. At every stationary point of the response, including the two maxima of Eq.~\eqref{eq:maxima} and the central minimum, the slope vanishes and that channel contributes no local information. A neighboring channel, displaced in delay, can still be informative there. Because the three outputs are detected separately, their likelihoods multiply and their information adds:
\begin{equation}
\Ifull(\tau)=\sum_{i=1}^{M}\mathcal{I}_i(\tau)=\Tint\sum_{i=1}^{M}\frac{\lambda_i'(\tau)^2}{\lambda_i(\tau)} .
\label{eq:fi_full}
\end{equation}
Displaced channels can therefore cover each other's blind spots. This full-count information assumes that the calibrated absolute rates remain valid during the measurement.

\subsection{Information in the channel fractions}

The ratio estimator uses only how the counts are divided among the channels. Let $\lambda_{\mathrm{tot}}=\sum_i\lambda_i$ and $p_i=\lambda_i/\lambda_{\mathrm{tot}}$, the model counterpart of the reference ratio $R_i$. Given $\Ntot=n$, the counts follow a multinomial distribution, and the fractions carry Fisher information $n\sum_i p_i'^2/p_i$. Averaging over the Poisson-distributed total, whose mean is $\Tint\lambda_{\mathrm{tot}}$, gives the composition information
\begin{equation}
\Icomp(\tau)=\Tint\,\lambda_{\mathrm{tot}}\sum_{i=1}^{M}\frac{p_i'(\tau)^2}{p_i(\tau)} .
\label{eq:fi_comp}
\end{equation}
The total count adds
\begin{equation}
\Itot(\tau)=\Tint\,\frac{\lambda_{\mathrm{tot}}'(\tau)^2}{\lambda_{\mathrm{tot}}(\tau)},\qquad
\Ifull=\Icomp+\Itot ,
\label{eq:fi_decomp}
\end{equation}
which follows from Eq.~\eqref{eq:fi_full} by writing $\lambda_i=\lambda_{\mathrm{tot}}p_i$ and using $\sum_i p_i'=0$. The decomposition separates information in the relative channel counts from information in the summed rate. Where the total rate is locally flat, the composition term carries all of the local information. Where it changes, absolute counts can add sensitivity.

The composition term is the relevant benchmark for the ratio estimator. Empty windows contribute nothing to it, whereas the low-count RMSE of Sec.~\ref{sec:benchmark} is averaged only over windows that yield an estimate. Dividing either information by $\Tint\lambda_{\mathrm{tot}}$, the mean number of registered photons per window, gives the information per photon, including background. We express each as a local timing scale per photon,
\begin{equation}
\sigma_{k}(\tau)=\left[\frac{\mathcal{I}_{k}(\tau)}{\Tint\lambda_{\mathrm{tot}}(\tau)}\right]^{-1/2},\qquad k\in\{\mathrm{full},\mathrm{comp}\}.
\label{eq:crb}
\end{equation}

Both scales are independent of $\Tint$. With $\overline{N}$ photons, $\sigma_{\mathrm{full}}/\sqrt{\overline{N}}$ is the Cram\'er--Rao lower bound on the standard deviation of any locally unbiased estimator that uses the calibrated rates~\cite{cramer1946mathematical,kay1993fundamentals}. The scale $\sigma_{\mathrm{comp}}/\sqrt{\overline{N}}$ is the corresponding bound when only the channel fractions are used. Both describe small changes near a given delay. Related mode-selective SFG experiments have used the same quantities to estimate small temporal and spectral separations between incoherent optical signals~\cite{donohue2018quantum,ansari2021achieving}.

If the overall signal strength fluctuates, part of the absolute-count information is lost. With negligible background, the usable information falls to the composition term. This is why rate stability matters whenever absolute counts are used for timing, and why ratios are a robust default.

\subsection{Evaluation on the measured calibration}
\label{sec:fisher_data}

\begin{figure*}[t]
\centering
\includegraphics[width=0.95\textwidth]{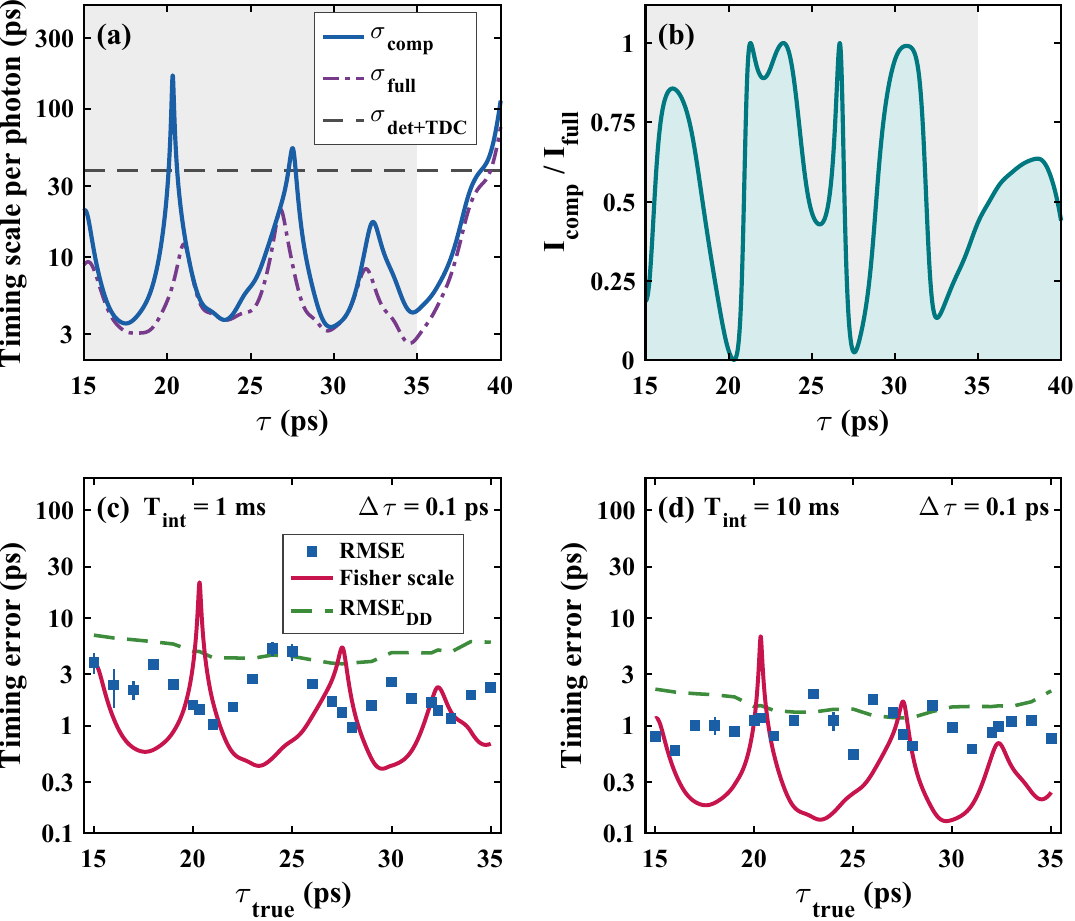}
\caption{Fisher information of the measured HG$_1$ calibration. (a)~Timing scale per photon from the channel fractions ($\sigma_{\mathrm{comp}}$, solid) and from all counts ($\sigma_{\mathrm{full}}$, dash-dotted). The dashed line is the jitter $\sigdd=38.1$~ps. Panel (b)~share of the information carried by the fractions, $\Icomp/\Ifull$. Gray bands in (a),(b) mark the delays tested in Fig.~\ref{fig:benchmark}. Panels (c),(d)~measured RMSE on the 0.1-ps grid at $\Tint=1$ and 10~ms (squares, $\pm1$ standard error over 128 and 85 windows), at the tested delays and at the peaks of $\sigma_{\mathrm{comp}}$. Solid lines show the Fisher scale $\sigma_{\mathrm{comp}}/\sqrt{\overline{N}}$, and dashed lines show $\sigdd/\sqrt{\overline{N}}$. Only the squares are measured; the lines come from the calibration.}
\label{fig:fisher}
\end{figure*}

We apply the decomposition to the HG$_1$ calibration scan of Sec.~\ref{sec:ratios}, shown in Fig.~\ref{fig:fisher}. We obtain the rate of each channel and its slope at every calibrated delay by local Poisson regression of the calibration counts, with a cross-validated bandwidth of 0.5~ps. We then evaluate Eq.~\eqref{eq:crb}. The scale $\sigma_{\mathrm{comp}}$ is the local timing scale of one photon. After $\overline{N}$ photons it becomes $\sigma_{\mathrm{comp}}/\sqrt{\overline{N}}$.

Over the 15--35~ps delays of Fig.~\ref{fig:benchmark}, the channel fractions give a median of 6.2~ps per photon, and as little as 3.4~ps as shown in Fig.~\ref{fig:fisher}(a). A single timestamp gives 38.1~ps, and $\sigma_{\mathrm{comp}}$ lies below it at 95\% of these delays. A typical converted photon therefore pins down the delay about six times better than one timestamp. The scale peaks sharply near 20.3, 27.5, and 32.3~ps, where all three ratios are locally flat. There the total rate still changes, so $\sigma_{\mathrm{full}}$ stays finite, and the share carried by the fractions drops sharply as shown in Fig.~\ref{fig:fisher}(b). Above about 38~ps every channel is weak, and both scales rise steeply. Over the tested delays, the fractions carry 56\% of the information on average.

We now compare this scale with the measured RMSE at each applied delay as shown in Figs.~\ref{fig:fisher}(c) and~\ref{fig:fisher}(d). At 10~ms we use the 85 test windows of the benchmark protocol (Sec.~\ref{sec:benchmark}). At 1~ms we use 128 consecutive windows from the same test interval. The Fisher curve is evaluated on the full calibration grid, every 0.1~ps, with $\overline{N}$ interpolated between the measured delays. Its peaks fall between the tested delays. We therefore also measure the RMSE at the three peak delays, with the same windows, calibration, and estimator. The measured error does not reach the Fisher limit. At 1~ms the RMSE is a median of 2.7 times the Fisher scale $\sigma_{\mathrm{comp}}/\sqrt{\overline{N}}$. It comes within a factor of two at only 7 of the 21 tested delays, as shown in Fig.~\ref{fig:fisher}(c). At 10~ms, with ten times more photons, the median ratio grows to 3.2 shown in Fig.~\ref{fig:fisher}(d). The RMSE therefore falls more slowly than $1/\sqrt{\overline{N}}$, which counting noise cannot explain. The likely cause is a small mismatch between the calibration and the test windows, such as drift, together with the ambiguities discussed above. Even so, the RMSE stays below the timestamp-averaging reference at 19 of the 21 delays at 1~ms and at 17 of them at 10~ms. At the peak delays, the measured RMSE stays below the local scale at 1~ms, and at the two tallest peaks at 10~ms. There the ratios are flat, so the local bound diverges and overstates the error. Above about 38~ps, outside the delays of Fig.~\ref{fig:benchmark}, the information itself is low and can be seen in Fig.~\ref{fig:fisher}(a). This matches the failures there in Fig.~\ref{fig:retrieval}.

\subsection{Comparison with Gaussian pumps}
\label{sec:fisher_compare}

\begin{figure*}[t]
\centering
\includegraphics[width=0.95\textwidth]{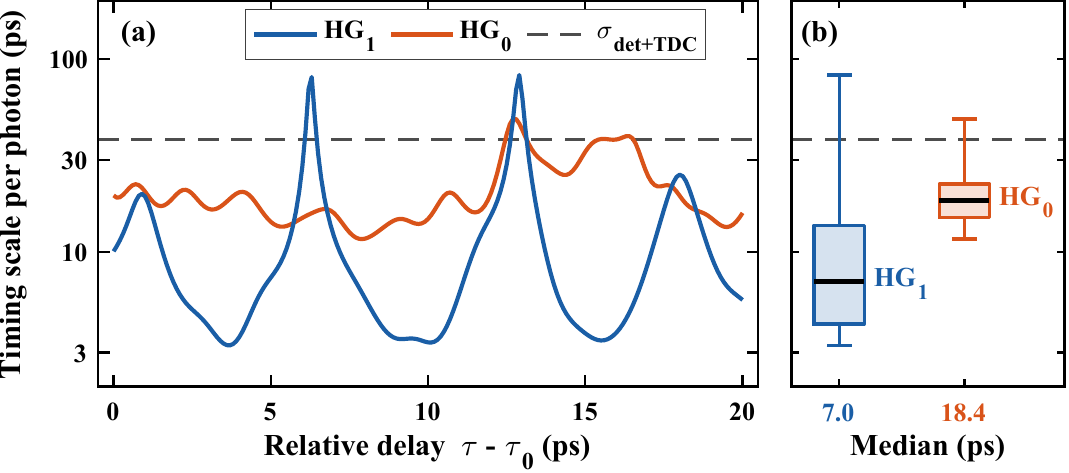}
\caption{Timing scale per photon from the channel fractions, $\sigma_{\mathrm{comp}}$ of Eq.~\eqref{eq:crb}, for HG$_1$ and Gaussian HG$_0$ pumps. Each curve is a local Poisson regression of that pump's hold-out calibration, with a 0.5-ps bandwidth, evaluated every 0.1~ps. (a)~Over the 21 tested delays, plotted against $\tau-\tau_0$, where $\tau_0$ is the first tested delay (15~ps for HG$_1$ and 30~ps for HG$_0$). (b)~Distribution over the same range. Boxes span the quartiles, whiskers span the full range, and black lines mark the medians, whose values are given on the axis. Dashed lines show the jitter $\sigdd$.}
\label{fig:fisher_compare}
\end{figure*}

The same analysis shows why the HG$_1$ pumps win at equal photon numbers. We apply it to both pumps, with the same local Poisson regression and the same 0.5-ps bandwidth, as shown in Fig.~\ref{fig:fisher_compare}. For a like-for-like comparison, each curve comes from that pump's hold-out calibration in the benchmark of Sec.~\ref{sec:benchmark}. The two tested ranges lie at different delays, 15--35~ps for HG$_1$ and 30--50~ps for HG$_0$. We therefore plot each curve against $\tau-\tau_0$, where $\tau_0$ is that pump's first tested delay. This shift of origin does not change the information, which depends only on slopes.

Over the tested range, the HG$_1$ fractions give a median timing scale of 7.0~ps per photon. The Gaussian fractions give 18.4~ps. A converted photon thus times the delay about 2.6 times more finely with HG$_1$ pumps. This corresponds to about seven times more Fisher information per photon. The HG$_1$ box lies entirely below the Gaussian box shown in Fig.~\ref{fig:fisher_compare}(b), so the gain holds across the range, not only at the median. Both scales stay below the 38.1-ps jitter except in narrow regions. This is why both pumps beat timestamp averaging so clearly at the lowest photon numbers in Fig.~\ref{fig:benchmark}.

The HG$_1$ median here, 7.0~ps, is slightly above the 6.2~ps of Fig.~\ref{fig:fisher}. The two numbers come from different HG$_1$ calibrations. The first comes from the separate calibration scan (Fig.~\ref{fig:fisher}), and the second from the hold-out segments of the benchmark recordings (Fig.~\ref{fig:fisher_compare}). The peaks of the HG$_1$ curve also shift by up to about 1~ps between the two. This is the same kind of calibration drift that limits the RMSE at long integration times (Sec.~\ref{sec:fisher_data}).

The two curves also differ in shape and can be seen in Fig.~\ref{fig:fisher_compare}(a). With Gaussian pumps, each channel response is close to a single Gaussian. The ratio of two neighboring channels then changes almost exponentially with delay. The information is spread nearly evenly, and the curve stays almost flat. With HG$_1$ pumps, the lobes and central depressions make the fractions change sharply over most of the range. The timing scale is small almost everywhere, with narrow peaks where all three fractions are locally flat. These peaks are the price of the two-lobe shape.

The measured RMSE ratio approaches this factor of 2.6 as photons accumulate. It reaches 2.0--2.7 between 100 and 400 photons (Fig.~\ref{fig:benchmark}). At two photons it is only 1.2--1.3, because so few photons leave the estimate coarse for either pump (Sec.~\ref{sec:benchmark}).

\section{Discussion}
\label{sec:discussion}

The pump waveform decides where the conversion responses are sensitive to delay. HG$_1$ pumps add slopes, while the positions and widths of the pumps decide how these slopes overlap across channels. A useful pump design must do two things at once. First, it must make the ratios change quickly near every delay, which is what $\Icomp$ rewards. Second, it must keep distant delays distinguishable across the whole search interval, which local information does not see. A steep local response can therefore coexist with a large reconstruction error. The plateaus and jumps in Fig.~\ref{fig:retrieval} show that the second requirement is not yet fully met.

The two analyses address these two requirements. The Fisher information describes sensitivity to small changes near a given delay. The measured RMSE also includes bias, calibration mismatch, and assignments to distant candidates. Comparing the two shows where each requirement fails, as shown in Fig.~\ref{fig:fisher}. Over most delays the local information is high, yet the error stays well above the Fisher scale. There, better calibration, such as interleaved reference scans or drift tracking, should help most. Above about 38~ps the information itself is low, and only a different pump design can help. The independent-Poisson model can be tested with the variance-to-mean ratios and cross-channel correlations of nonoverlapping windows.

The comparison with Gaussian pumps supports this picture from the other side. At equal photon numbers, an HG$_1$ photon carries about seven times more information in the channel fractions (Fig.~\ref{fig:fisher_compare}). The measured error is 2.0 to 2.7 times lower once a hundred photons are collected (Fig.~\ref{fig:benchmark}), close to the factor of 2.6 in timing scale. The two experiments also differ in their spectral settings and count rates. A simulation at equal channel centers, root-mean-square duration, and photon budget would show how much of the difference comes from the pump shape alone.

Several limitations remain. Because the pumps repeat every 40~ps, the optical readout determines the delay only modulo the comb period, as for Gaussian pumps~\cite{khan2026precise}. The realized pump fields were characterized through their conversion responses. A phase-resolved measurement would confirm the $\pi$ step of the HG$_1$ design~\cite{monmayrant2010guide}. The comparison with Gaussian pumps is made at equal numbers of recorded photons. It measures the information per detected photon, not the throughput of each design (Sec.~\ref{sec:benchmark}). Finally, using absolute rates in addition to ratios requires a stable calibration or a model that tracks fluctuations in signal strength and channel response. A likelihood-based estimator could include these effects naturally. The noise model may also need to go beyond independent Poisson statistics if the counts show excess dispersion or correlations.

These points also suggest how to go further. Because the pump is defined in software, its shape, duration, and timing can be optimized for a target delay range and photon budget. One option is to maximize the minimum of $\Icomp$ across the range while penalizing similar reference vectors at distant delays. More channels, other temporal modes, and estimators that weigh composition and total-rate information could extend the approach. The same front end is compatible with programmable mode-selective conversion~\cite{shahverdi2017quantum,garikapati2023programmable,serino2023realization}. This points toward timing receivers that adapt their pump waveforms to the signal they expect.

\section{Conclusion}
\label{sec:conclusion}

We have shown that the shape of the pump pulses can do part of the work of a fast detector. HG$_1$ pumps give each SFG channel a two-lobe response, as the intensity-overlap model predicts, and the way detections are shared among the overlapping channels encodes the arrival time. From about two detected photons, this reading is four times more precise than timestamp averaging with the same detectors. The advantage over timestamp averaging narrows as photons accumulate. The advantage over Gaussian pumps does the opposite: it grows from 1.2--1.3 times at two photons to 2.0--2.7 times between 100 and 400 photons.

The Fisher-information decomposition introduced here explains these trends. It separates the information carried by the channel fractions from that carried by the total rate. An HG$_1$ photon carries a median timing scale of 7~ps, five times finer than the detector jitter and 2.6 times finer than a Gaussian-pump photon. At long integration times the measured error stays well above this scale. Calibration mismatch and ambiguity between distant delays, not counting noise, then set the limit.

Both limits can be addressed. Interleaved calibration or drift tracking should bring the error closer to the Fisher scale, and a likelihood-based estimator could also use the total-rate information that ratios discard. Because the pump is defined in software, its shape and timing can be optimized so that the response stays steep near every delay while distant delays remain distinct. Such a receiver suits settings where photons are scarce and cryogenic detectors are impractical. Examples include single-photon lidar over long or lossy paths~\cite{mccarthy2009long,rehain2020noise,hadfield2023single} and clock synchronization in quantum networks~\cite{giovannetti2001quantum,liao2017satellite,sidhu2021advances}, many of which operate in the telecom band.

\section*{Data availability}
The data supporting the findings of this article are available from the authors upon reasonable request.

\bibliography{references}

\end{document}